\documentclass[11pt]{article}
\usepackage{lmodern}
\usepackage[letterpaper,margin=1in]{geometry}
\usepackage{amsmath,amssymb,amsthm,mathtools}
\usepackage{microtype}
\usepackage{booktabs}
\usepackage{graphicx}
\usepackage{placeins}
\usepackage{hyperref}
\hypersetup{hidelinks,pdftitle={Limits of Polynomial Converse Lyapunov Theory: Global Nonexistence and Exponential Degree Complexity},pdfauthor={Yuxiang Zhao, Tianqi Zhao, Ting Gan}}
\allowdisplaybreaks[2]
\newtheorem{theorem}{Theorem}
\newtheorem{lemma}{Lemma}
\newtheorem{proposition}{Proposition}
\newtheorem{corollary}{Corollary}
\newtheorem{remark}{Remark}
\newcommand{\R}{\mathbb R}
\newcommand{\norm}[1]{\left\lVert #1\right\rVert}
\newcommand{\Lie}{\mathcal L_f}

\newcommand{\Dstar}{D^*_{n,d,R,K}}
\newcommand{\Dinv}{D^{\mathrm{inv}}_{n,d,R,K}}
\newcommand{\Dsos}{D^{*,\mathrm{SOS}}_{n,d,R,K}}
\newcommand{\Dsosinv}{D^{\mathrm{inv},\mathrm{SOS}}_{n,d,R,K}}
\title{Limits of Polynomial Converse Lyapunov Theory:\\[2pt] Global Nonexistence and Exponential Degree Complexity}
\author{Yuxiang Zhao\textsuperscript{1}, Tianqi Zhao\textsuperscript{2}, Ting Gan\textsuperscript{1}\\[6pt]
{\small \textsuperscript{1}School of Computer Science, Wuhan University, Wuhan, China}\\
{\small \textsuperscript{2}Zhongguancun Laboratory, Beijing, China}\\[3pt]
{\small \texttt{yuxiangzhao@whu.edu.cn, zhaotq@zgclab.edu.cn, ganting@whu.edu.cn}}}
\date{}
\begin{document}
\maketitle

\begin{abstract}
We study global existence and regional degree complexity of polynomial Lyapunov functions for exponentially stable polynomial differential equations. On a fixed ball, for every fixed exponential overshoot $K>1$, we prove that the worst-case minimum Lyapunov degree is $\exp(\Theta(\chi))$ in two specified dimension–degree classes, where $\chi=L/\lambda$ is the Lipschitz-to-decay ratio. In contrast, when $K=1$, a quadratic Lyapunov function always suffices. The matching lower bound applies to every strict polynomial Lyapunov function, without restrictions on coefficients, conditioning, or decrease margins. The hard systems are globally exponentially stable with forward-invariant verification balls and can be realized in dimension eight with vector-field degree at most 103, or in dimension 102 with degree at most nine. A general alternating-reachability principle converts exponentially many finite itineraries and exact flow reversals into an algebraic zero-counting obstruction. It also yields exponential lower bounds for rational Lyapunov functions with denominators nonvanishing on the punctured verification ball and continuous extensions to the origin. We give an independent Bernstein-approximation proof of a single-exponential upper bound, constructing a sum-of-squares Lyapunov polynomial that is globally positive definite and coercive. Thus polynomial and sum-of-squares Lyapunov functions have the same sharp worst-case exponential degree order in the specified classes. As a complementary global result, for every prescribed $K>1$, we construct a globally exponentially stable planar quadratic vector field that admits no global positive definite polynomial with nonpositive Lie derivative. This counterexample has minimal state dimension and vector-field degree, and its admissible exponential rates and overshoots are characterized exactly.
\end{abstract}

\section{Introduction}
Polynomial Lyapunov functions allow stability questions for polynomial differential equations to be expressed as algebraic inequalities. Their use in sum-of-squares optimization raises two distinct converse questions: whether a polynomial certificate exists, and what degree may be necessary when it does. Exponential stability permits a precise quantitative study of the second question. We fix the state dimension, vector-field degree, verification radius, and exponential overshoot, and measure complexity against the ratio $\chi=L/\lambda$ of a Lipschitz constant to an exponential decay rate.

\paragraph{Prior converse results and the quantitative question.}
Peet~\cite{Peet2009} established polynomial converse Lyapunov theorems on bounded regions. Peet and Papachristodoulou~\cite{PeetPap2012} subsequently constructed sum-of-squares Lyapunov functions and explicitly stated a single-exponential degree bound in a Lipschitz-to-decay ratio. Their Lipschitz constant is measured on an enlarged ball; with dimension, polynomial degree, and overshoot fixed, polynomial norm equivalence controls that constant by a fixed multiple of the derivative norm on the verification ball. We therefore do not claim the single-exponential upper-bound order as new. We supply an independent uniform proof and establish a matching lower bound in the fixed classes specified below. The lower bound shows that the exponential dependence cannot be replaced by any polynomial dependence on $\chi$, even if the polynomial's exponent is allowed to depend on the fixed structural parameters.

Ahmadi and Parrilo~\cite[Theorem~4.3]{AP2013} showed that polynomial Lyapunov degree is unbounded for asymptotically stable homogeneous systems of fixed dimension and vector-field degree. Unboundedness in that class does not determine growth in quantitative exponential-stability parameters. Here the lower-bound instances satisfy a global exponential estimate, the verification ball is forward invariant, and the actual Lipschitz-to-optimal-decay ratio is $\Theta(N)$ while every polynomial certificate has degree $2^{\Omega(N)}$.

\paragraph{Global nonexistence and its minimal realization.}
Ahmadi, Krsti\'c, and Parrilo~\cite{AKP2011} constructed a globally asymptotically stable planar quadratic field without a global polynomial Lyapunov function and asked about global exponential stability. A cubic counterexample under exponential stability also follows by adding linear damping to the center of Bacciotti and Rosier~\cite[Proposition~5.2(a)]{BR2005}, reproduced in~\cite[Proposition~4.2]{AP2013}; we record this deduction in Remark~\ref{rem:cubic-antecedent}. The global result here gives a planar quadratic realization for every $K>1$, proves that neither state dimension nor vector-field degree can be reduced, and identifies the exact admissible exponential parameters. The boundary $K=1$ is positive: the squared Euclidean norm is then a quadratic Lyapunov function.

\paragraph{Main contributions.}
The principal quantitative result is a matching exponential lower bound for unrestricted strict polynomial Lyapunov functions on a fixed ball. It holds for every fixed $K>1$ in either of the classes $n\ge8,d\ge103$ and $n\ge102,d\ge9$. Our upper proof constructs an SOS polynomial with the same exponential degree order. Adding a small positive quadratic term makes the constructed polynomial globally positive definite and coercive without changing the regional degree order. This proves matching bounds for both polynomial and SOS Lyapunov functions; the SOS claim concerns the function itself, rather than multipliers certifying its Lie-derivative inequality.

The lower-bound mechanism is separated from its realization. Opposite exact reachability relations on two curves force opposite orderings of the values of every strictly decreasing certificate. A polynomial restricted to trigonometric polynomial curves has a bounded number of zeros, so many disjoint comparison intervals force high degree. Our construction supplies exponentially many such intervals through finite-itinerary branching, exact reversal of an internal flow, and an equal-radius intermediate-value argument. The method requires neither radial monotonicity nor a uniform decrease margin for the candidate. Cross multiplication gives the same exponential obstruction for rational Lyapunov functions regular away from the origin on the verification ball.

\paragraph{Organization.}
Section~\ref{sec:main} states the results. Section~\ref{sec:global} proves the minimal global counterexample. Section~\ref{sec:upper} gives the SOS upper bound. Section~\ref{sec:reachability} isolates the general lower-bound principle, and Section~\ref{sec:lower} realizes it with globally exponentially stable polynomial systems. Section~\ref{sec:discussion} summarizes the results and their scope. An explicit smooth-extension bound is provided in the appendix.

\subsection{Related work}

\paragraph{Classical converse theorems and SOS optimization.}
Classical converse Lyapunov theorems guarantee the existence of smooth Lyapunov functions under broad stability hypotheses: Massera~\cite{Massera1956} and Kurzweil~\cite{Kurzweil1956} established $C^1$ and $C^\infty$ certificates for uniformly asymptotically stable systems, Teel and Praly~\cite{TeelPraly2000} extended smooth converse constructions to robust $\mathcal{KL}$-stability for differential inclusions, and Rosier~\cite{Rosier1992} proved that every asymptotically stable continuous homogeneous vector field admits a homogeneous $C^k$ Lyapunov function of any prescribed finite regularity; see also~\cite{BR2005}. Because these constructions rely on unknown trajectory flows, they do not directly yield finite-dimensional verifiable templates. Numerical methods therefore split into non-polynomial discretization schemes---such as continuous piecewise affine (CPA) constructions via linear programming and PDE-based approximations~\cite{GieslHafstein2015Survey,GieslHafstein2015CPA}---and algebraic optimization frameworks. Following Parrilo~\cite{Parrilo2000} and Papachristodoulou and Prajna~\cite{PapachristodoulouPrajna2002}, sum-of-squares (SOS) programming has become a standard tool for certifying stability of polynomial vector fields via semidefinite programming, with extensive applications to regional stability and region-of-attraction estimation~\cite{TanPackard2008,Chesi2011,HenrionKorda2014}. This practice motivates the two quantitative converse questions studied here: when an algebraic certificate exists, and how its minimal degree scales with quantitative stability parameters.

\paragraph{Global/local nonexistence and rational certificates.}
Without exponential stability, polynomial Lyapunov functions can fail even locally. Beyond the global planar quadratic counterexample of Ahmadi, Krsti\'c, and Parrilo~\cite{AKP2011}, Ahmadi and El Khadir~\cite{AhmadiElKhadir2018} exhibited a planar degree-seven globally asymptotically stable polynomial system without even a local real-analytic (hence local polynomial) Lyapunov function. More recently, Liu and Fitzsimmons~\cite{LF2026} resolved the homogeneous case negatively by constructing a planar homogeneous cubic asymptotically stable vector field that admits no polynomial Lyapunov function. By contrast, Ahmadi and El Khadir~\cite{AhmadiElKhadir2020} showed that every asymptotically stable $C^1$ homogeneous vector field admits a rational Lyapunov function with a structured denominator; they also prove qualitative unboundedness of the numerator degree in fixed dimension and degree. Under global exponential stability, Theorem~\ref{thm:global} sharpens the cubic antecedent in Remark~\ref{rem:cubic-antecedent} to minimal state dimension and vector-field degree ($n=2, d=2$) for every prescribed overshoot $K>1$ and characterizes the exact admissible exponential parameters. Moreover, whereas rational certificates overcome polynomial nonexistence for asymptotically stable homogeneous fields~\cite{AhmadiElKhadir2020,LF2026}, Corollary~\ref{cor:rational-hard} shows that on bounded regions under exponential stability, rational functions $P/Q$ regular on the punctured verification ball still incur the same $\exp(\Theta(\chi))$ degree obstruction as polynomials.

\paragraph{Degree complexity and effective Positivstellens\"atze.}
Quantitative spatial derivative estimates for flows and converse Lyapunov functions were studied by Peet~\cite{PeetDerivatives2009}, underpinning the regional polynomial and SOS converse bounds of~\cite{Peet2009,PeetPap2012}. On the lower-bound side, prior results established qualitative unboundedness rather than quantitative scaling in $\chi = L/\lambda$: besides the homogeneous unboundedness result of~\cite[Theorem~4.3]{AP2013}, Ahmadi and Jungers~\cite{AhmadiJungers2016} showed that no fixed degree suffices for common polynomial or SOS Lyapunov functions of arbitrarily switched linear systems (motivating composite alternatives such as path-complete graph Lyapunov functions~\cite{AhmadiJungersParriloRoozbehani2014}). Theorem~\ref{thm:regional} supplies an independent uniform Bernstein-approximation proof of the single-exponential SOS upper bound and establishes a matching $\exp(\Theta(\chi))$ lower bound for single autonomous exponentially stable polynomial fields in fixed dimension--degree classes. We emphasize that our upper bound controls the degree of $V$ itself, not the degree of Putinar Positivstellensatz multipliers~\cite{Putinar1993} required to certify $-\Lie V > 0$ on $B_R \setminus \{0\}$. Effective versions of Putinar's Positivstellensatz give quantitative bounds on representation degree~\cite{NieSchweighofer2007,BaldiMourrain2023,BaldiSlot2024}. In a recent preprint, Zhao and Gan~\cite{ZhaoGan2026Putinar} establish a uniform $O(\delta^{-1/2}\log^2(2/\delta))$ certificate-degree bound for normalized objectives of bounded degree in a fixed Archimedean quadratic module with positivity margin $\delta$, and a matching lower bound for a fixed three-variable module. These bounds quantify the cost of representing a given positive polynomial; our results instead quantify the degree of the Lyapunov polynomial that must first be found. Moreover, the strict-positivity hypothesis in such effective bounds does not directly apply to $-\Lie V$ on the entire ball, since $-\Lie V(0)=0$.

\paragraph{Computational complexity and undecidability.}
A parallel line of work investigates the algorithmic complexity of deciding stability of polynomial vector fields. Early results established hardness for deciding asymptotic stability of homogeneous cubic fields~\cite{Ahmadi2012,AP2013}. Recently, Korda~\cite{Korda2026} proved that Lyapunov stability of rational homogeneous polynomial vector fields is undecidable at fixed dimension and degree, and reports analogous undecidability results for global asymptotic and global exponential stability of non-homogeneous polynomial fields. Complementing this, Shevchenko, Liu, and Liu~\cite{ShevchenkoLiuLiu2026} proved $\Sigma_1^0$-completeness of global asymptotic stability for homogeneous polynomial vector fields of any sufficiently large dimension and any odd degree $d \ge 3$. These decision-theoretic barriers concern qualitative stability without a quantitative promise. In contrast, our regional analysis operates under an explicit exponential-stability budget $\chi = L/\lambda$, where polynomial and SOS certificates are guaranteed to exist yet suffer an intrinsic $\exp(\Theta(\chi))$ representation complexity. Methodologically, our Fourier-clock lifting in Section~\ref{sec:degree9}, which trades dimension for degree from $(n=8, d=103)$ to $(n=102, d=9)$, parallels the dimension-for-degree reduction via Veronese liftings used in~\cite{ShevchenkoLiuLiu2026}.

\section{Problem formulation and main results}
\label{sec:main}
For a polynomial vector field $f:\R^n\to\R^n$ with $f(0)=0$, denote its flow by $\phi_t$. Write $B_R=\{z\in\R^n:\norm{z}\le R\}$, and use Euclidean norms and induced operator norms. We say that $f$ satisfies an exponential estimate on $B_R$ with overshoot $K\ge1$ and rate $\lambda>0$ if every solution from $B_R$ exists for all $t\ge0$ and
\begin{equation}
 \norm{\phi_t(z)}\le Ke^{-\lambda t}\norm{z}
 \qquad(z\in B_R,\ t\ge0).
\label{eq:stability}
\end{equation}
Global exponential stability means that the same estimate holds on all of $\R^n$ with the same constants. The verification ball need not be forward invariant unless explicitly required.

A strict polynomial Lyapunov function on $B_R$ is a real polynomial $V$ satisfying
\begin{equation}
 V(0)=0,\qquad V(z)>0,\qquad
 \Lie V(z):=\mathrm D V(z)f(z)<0
 \quad(z\in B_R\setminus\{0\}).
\label{eq:lyap}
\end{equation}
All degrees are total degrees. There are no restrictions on coefficients, conditioning, or vanishing order. A global certificate satisfies these inequalities on $\R^n\setminus\{0\}$. Radial unboundedness is not required in the global nonexistence theorem. A polynomial is a sum of squares (SOS) if it is a finite sum of squares of real polynomials.

Fix integers $n,d\ge1$, $R>0$, and $K\ge1$. Let $\mathcal F_{n,d,R,K}(\chi)$ be the class of real polynomial fields of degree at most $d$ satisfying \eqref{eq:stability} for some $\lambda>0$, with
\[
 L:=\max_{B_R}\norm{Df},\qquad L/\lambda\le\chi.
\]
Positive decay implies $L>0$. Differentiating the flow estimate at zero gives $\norm{e^{tDf(0)}}\le Ke^{-\lambda t}$, which implies $\lambda\le L$, so $\chi\ge1$. Define
\begin{equation}
 \Dstar(\chi)=\sup_{f\in\mathcal F_{n,d,R,K}(\chi)}
 \min\{\deg V: V\text{ satisfies \eqref{eq:lyap}}\},
\label{eq:degree}
\end{equation}
with an empty minimum set to infinity. Define $\Dinv$ by restricting to fields with forward-invariant $B_R$. Define $\Dsos$ and $\Dsosinv$ by additionally requiring the candidate $V$ to be SOS. The pointwise and class inclusions give
\begin{equation}
 \Dinv\le\Dstar\le\Dsos,
 \qquad
 \Dinv\le\Dsosinv\le\Dsos.
\label{eq:inclusions}
\end{equation}
No ordering between $\Dstar$ and $\Dsosinv$ is needed. Using a condition budget makes these definitions independent of which admissible decay rate is supplied for a field.

\begin{theorem}[Minimal global nonexistence and exact parameters]
\label{thm:global}
For every $K>1$ and $\varepsilon>0$, set $a=\log K/\pi$ and $J(x,y)=(-y,x)$. The planar quadratic field
\[
 f(z)=y(aI+J)z-\varepsilon z
\]
is globally exponentially stable and admits no global positive definite polynomial with nonpositive Lie derivative. Its admissible global exponential estimates with positive rate are exactly those with overshoot $C\ge K$ and rate $0<\lambda\le\varepsilon$.

The state dimension and vector-field degree are both minimal. More generally, in the class of polynomial fields of degree at most $d$ on $\R^n$ satisfying a global exponential estimate with prescribed overshoot bound $K$, a global strict polynomial Lyapunov function is guaranteed if and only if at least one of $n=1$, $d=1$, or $K=1$ holds. In each positive case a quadratic polynomial suffices.
\end{theorem}

\begin{theorem}[Sharp regional polynomial and SOS degree complexity]
\label{thm:regional}
For every fixed $n,d,R,K$, there is a constant $C_{n,d,K}>0$ such that for every $\chi\ge1$,
\begin{equation}
 \Dsos(\chi)\le\exp(C_{n,d,K}(1+\chi)).
\label{eq:upper}
\end{equation}
In fact, every field in the class has an SOS Lyapunov polynomial of that degree with
\begin{equation}
 V(z)\ge\tfrac1{16}\norm{z}^2\quad(z\in\R^n),\qquad
 \Lie V(z)\le-\tfrac L2\norm{z}^2\quad(z\in B_R).
\label{eq:strong-margins}
\end{equation}
For each fixed $K>1$, if either
\[
 (n\ge8\ \text{and}\ d\ge103)
 \qquad\text{or}\qquad
 (n\ge102\ \text{and}\ d\ge9),
\]
there are $c_K>0$ and $\chi_K<\infty$ such that, for every $R>0$ and $\chi\ge\chi_K$,
\begin{equation}
 \exp(c_K\chi)\le\Dinv(\chi),\qquad
 \Dsos(\chi)\le\exp(C'_{n,d,K}\chi).
\label{eq:sharp}
\end{equation}
Together with \eqref{eq:inclusions}, these bounds give $\exp(\Theta(\chi))$ for all four worst-case degree functions. The lower-bound fields can be chosen globally exponentially stable with forward-invariant $B_R$. For $K=1$, all four functions equal two.
\end{theorem}

The dimension and degree thresholds in Theorem~\ref{thm:regional} are sufficient, not claimed to be minimal. The assertion concerns the exponential order in the specified fixed classes; it does not settle every low-dimensional, low-degree class. The constants are independent of $R$ by spatial rescaling. At $K=1$, differentiating \eqref{eq:stability} squared at $t=0$ proves the strict decrease of $\norm{z}^2$; no affine polynomial has a strict minimum at the origin. The degree-two conclusion also holds in the scalar and linear subclasses. In the scalar case, convergence to zero from every point of the ball forces $xf(x)<0$ throughout its punctured interior and boundary, so $V=x^2$ works even without an assumed invariant ball. The SOS degree bound concerns the Lyapunov function and makes no claim about the degrees of multipliers certifying its regional derivative inequality.

The lower-bound proof also applies to rational functions $P/Q$ with $Q$ nonvanishing on the punctured verification ball and with a continuous Lyapunov extension to the origin. Corollary~\ref{cor:rational-hard} gives the corresponding matching degree order when degree is measured by $\deg P+\deg Q$ or by $\max\{\deg P,\deg Q\}$.

\section{Minimal global nonexistence counterexamples}
\label{sec:global}
Let $J(x,y)=(-y,x)$. Given $a>0$ and $\varepsilon>0$, consider the quadratic field
\begin{equation}
 f(z)=y(aI+J)z-\varepsilon z,\qquad z=(x,y),
 \quad\text{or}\quad
 \begin{cases}
 \dot x=axy-y^2-\varepsilon x,\\
 \dot y=xy+ay^2-\varepsilon y.
 \end{cases}
\label{eq:global-field}
\end{equation}

\subsection{Global exponential stability and polynomial nonexistence}
\begin{figure}[tb]
 \centering
 \includegraphics[width=\linewidth]{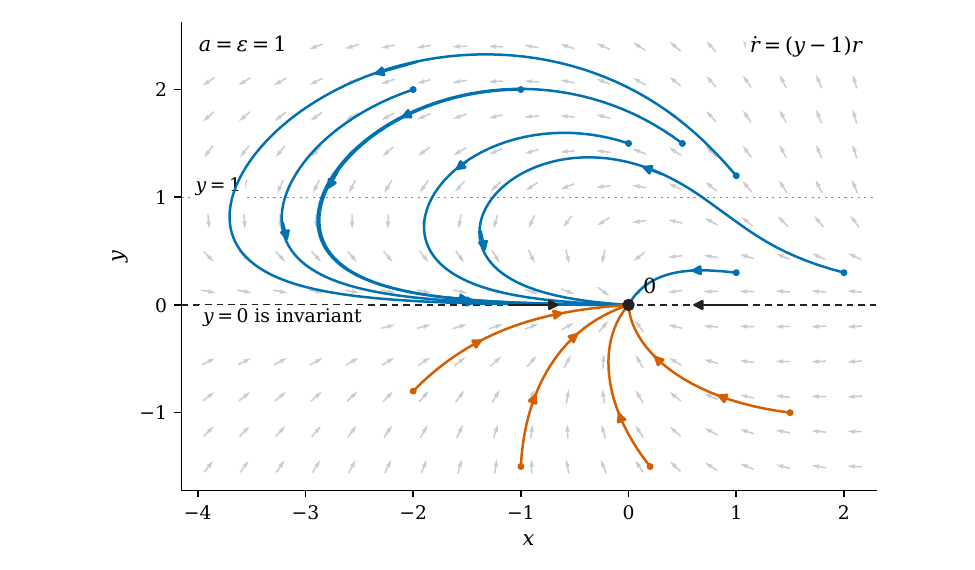}
 \caption{The quadratic field \eqref{eq:global-field} with $a=\varepsilon=1$. The horizontal axis and both open half-planes are invariant. Numerical trajectories illustrate the dynamics; global stability and polynomial nonexistence follow from the analytic proof. The global exponential overshoot is $e^\pi$.}
 \label{fig:quadratic}
\end{figure}

Since $\dot y=y(x+ay-\varepsilon)$, the open upper and lower half-planes, and the axis $y=0$, are invariant on every finite existence interval. For a nonzero solution, write $z=r(\cos\theta,\sin\theta)$ with a continuous lift of the angle. Direct differentiation gives
\begin{equation}
 \dot\theta=y=r\sin\theta,\qquad
 \frac{d}{dt}\log r=a\dot\theta-\varepsilon.
\label{eq:globalpolar}
\end{equation}
In the upper half-plane the angle increases within an interval of length $\pi$; in the lower half-plane it decreases within such an interval; on the axis it is constant. Therefore $\theta(t)-\theta(0)\le\pi$. Integrating \eqref{eq:globalpolar} gives
\begin{equation}
 \norm{\phi_t(z)}\le e^{a\pi}e^{-\varepsilon t}\norm{z}.
\label{eq:global-stable}
\end{equation}
The estimate holds on the maximal forward existence interval and excludes finite-time escape. Nonzero solutions cannot reach the origin in finite time by uniqueness. Taking $a=\log K/\pi$ proves the required global exponential estimate. Figure~\ref{fig:quadratic} illustrates the integer-coefficient realization.

Suppose that a polynomial $V$ is globally positive definite and satisfies $\Lie V\le0$. Let $D=\deg V$ and let $V_D$ be its nonzero highest homogeneous part. Global positivity implies that $D\ge2$ is even. The degree-$D+1$ homogeneous part of $\Lie V$ is
\[
 \mathrm D V_D(z)\,[y(aI+J)z].
\]
This homogeneous polynomial has odd degree. If it were nonzero, it would be positive on some ray and would dominate all lower-degree terms there, contradicting $\Lie V\le0$. It therefore vanishes identically. Cancelling the polynomial factor $y$ yields
\[
 \mathrm D V_D(z)\,(aI+J)z=0.
\]
Write $V_D(r\cos\theta,r\sin\theta)=r^D p(\theta)$. The identity becomes
\[
 p'(\theta)+aD p(\theta)=0.
\]
Its only $2\pi$-periodic solution is zero, because $aD>0$. This contradicts $V_D\ne0$. In particular, the obstruction does not require radial unboundedness or strict negativity of the candidate's Lie derivative.

\subsection{Exact stability parameters and minimality}
The constants in \eqref{eq:global-stable} are intrinsic to this field. To verify this, put $q(z)=y(aI+J)z$ and let $\psi_s$ be its flow. Its degree-two homogeneity gives the exact identity
\begin{equation}
 \phi_t(z)=e^{-\varepsilon t}\psi_{s(t)}(z),\qquad
 s(t)=\frac{1-e^{-\varepsilon t}}{\varepsilon}.
\label{eq:damped-conjugacy}
\end{equation}
The same angular argument with $\varepsilon=0$ shows that $\psi_s$ exists for all $s\ge0$. Fix $0<\theta_0<\theta_1<\pi$ and start $\psi$ with radius $r_0$ and angle $\theta_0$. Along this flow,
\[
 r(\theta)=r_0e^{a(\theta-\theta_0)},\qquad
 s_* =\frac{C(\theta_0,\theta_1)}{r_0},\qquad
 C(\theta_0,\theta_1)=\int_{\theta_0}^{\theta_1}
 \frac{e^{-a(\theta-\theta_0)}}{\sin\theta}\,d\theta<\infty.
\]
For sufficiently large $r_0$, \eqref{eq:damped-conjugacy} reaches that direction at
\[
 t_{r_0}=-\varepsilon^{-1}\log\left(1-\frac{\varepsilon C(\theta_0,\theta_1)}{r_0}\right)\longrightarrow0,
 \qquad
 \frac{\norm{\phi_{t_{r_0}}(z)}}{r_0}
 =e^{a(\theta_1-\theta_0)-\varepsilon t_{r_0}}.
\]
Any global estimate with finite overshoot $C_0$ and rate $\lambda>0$ therefore forces $C_0\ge e^{a(\theta_1-\theta_0)}$. Letting $\theta_0\downarrow0$ and $\theta_1\uparrow\pi$ gives $C_0\ge e^{a\pi}$. On the invariant axis, $\phi_t(x,0)=e^{-\varepsilon t}(x,0)$, so necessarily $\lambda\le\varepsilon$. Conversely, \eqref{eq:global-stable} gives every pair
\begin{equation}
 0<\lambda\le\varepsilon,\qquad C_0\ge e^{a\pi}.
\label{eq:exact-pairs}
\end{equation}
Thus \eqref{eq:exact-pairs} describes exactly the admissible global exponential estimates; the least overshoot is a supremum and need not be attained at a finite state and time.

The minimality assertions have short proofs. For a scalar autonomous field whose origin is globally asymptotically stable, $xf(x)<0$ for every $x\ne0$: otherwise a nonzero equilibrium or a scalar trajectory unable to converge to zero would exist. Consequently $V(x)=x^2$ is a global strict Lyapunov function. Every exponentially stable linear field $f(z)=Az$ has a positive definite quadratic Lyapunov function, obtained from $A^\top P+PA=-I$. Finally, an exponential estimate with $K=1$ implies, by differentiation at $t=0$,
\[
 \Lie\norm{z}^2\le-2\lambda\norm{z}^2.
\]
These facts prove minimal state dimension two, minimal vector-field degree two, and the positive statement at $K=1$. Appending $\dot w=-\varepsilon w$ to \eqref{eq:global-field} extends the counterexample to every $n\ge2$ and every degree budget $d\ge2$: a global polynomial certificate would restrict to one on the invariant planar subspace. This completes the proof of Theorem~\ref{thm:global}.

\begin{remark}[An integer-coefficient realization]
Taking $a=\varepsilon=1$ gives
\[
 \dot x=xy-y^2-x,\qquad \dot y=xy+y^2-y.
\]
Its optimal rate is one and its least global overshoot at any positive rate is $e^\pi$. Its failure of global polynomial existence is compatible with the regional SOS converse in Section~\ref{sec:upper}; the nonexistence proof uses the behavior at infinity.
\end{remark}

\begin{remark}[A cubic antecedent and the scope of the contribution]
\label{rem:cubic-antecedent}
Let $g_\alpha$ be the cubic center of Bacciotti and Rosier~\cite[Proposition~5.2(a)]{BR2005}, reproduced in~\cite[Proposition~4.2]{AP2013}, with positive irrational $\alpha$. It has no nonconstant polynomial first integral. Its positive first integral
\[
 H(x,y)=(2x^2+y^2)^\alpha(x^2+y^2)
\]
is homogeneous of degree $\beta=2(\alpha+1)$ and satisfies
$\norm{z}^\beta\le H(z)\le2^\alpha\norm{z}^\beta$.
For $g_\alpha(z)-\varepsilon z$, Euler's identity gives $\dot H=-\beta\varepsilon H$, hence
\[
 \norm{\phi_t(z)}\le2^{\alpha/[2(\alpha+1)]}e^{-\varepsilon t}\norm{z}.
\]
The estimate ensures forward completeness. A global positive definite polynomial with nonpositive Lie derivative would have a highest homogeneous part $V_D$ satisfying $\mathcal L_{g_\alpha}V_D\le0$. Periodicity of every nonzero center orbit forces equality everywhere, contradicting the absence of a nonconstant polynomial first integral. Taking irrational $\alpha>0$ sufficiently small accommodates any prescribed $K>1$. This is an elementary deduction from the earlier center construction. Theorem~\ref{thm:global} sharpens the realization to quadratic degree, proves dimension and degree minimality, and calibrates the exponential parameters exactly.
\end{remark}

\section{Single-exponential SOS degree upper bounds}
\label{sec:upper}
We prove the upper bound by approximating the finite-time flow and integrating its squared polynomial approximation. The resulting Lyapunov polynomial is a sum of squares. A fixed positive quadratic term makes it positive definite and coercive on all of $\R^n$, while its decrease is required only on the prescribed ball.

Space and time rescaling via $z=Rx$, $s=Lt$ replaces $f$ by $g(x)=f(Rx)/(RL)$, preserves polynomial degrees, and gives $\max_{B_1}\norm{Dg}=1$ and exponential decay rate at least $1/\chi$. We first work in these normalized variables and write $f$ for $g$. Thus $\norm{f(x)}\le\norm{x}$ on $B_1$. No forward invariance assumption is needed.

\paragraph{A uniform smooth extension.}
There is a compactly supported $C^2$ field $F$, equal to $f$ on $B_{K+1}$ and with $F(0)=0$, such that
\begin{equation}
 \max\{\norm{F}_\infty,\norm{DF}_\infty,\norm{D^2F}_\infty\}\le M,
 \qquad M=M_{n,d,K}\ge1.
\label{eq:extension-M}
\end{equation}
Indeed, in the finite-dimensional space of polynomial fields of degree at most $d$, the bound $\norm{f}_{B_1}\le1$ controls every coefficient. It therefore controls all derivatives through order two on any fixed larger ball. Multiplication by a fixed smooth cutoff equal to one on $B_{K+1}$ gives \eqref{eq:extension-M}; Appendix~\ref{app:extension} gives an explicit value. The global flow $\Phi_t$ of $F$ agrees with the original flow for initial points in $B_1$, since \eqref{eq:stability} keeps their trajectories in $B_K$.

\paragraph{Finite-time energy and flow derivatives.}
Choose
\begin{equation}
T=\max\{1,\chi\log(2K)\},\qquad E=e^{MT},\qquad
W(x)=\int_0^T\norm{\Phi_t(x)}^2\,dt.
\label{eq:SOS-time}
\end{equation}
The flow identity gives
\begin{equation}
\mathcal L_f W(x)=\norm{\Phi_T(x)}^2-\norm{x}^2
\le-\frac34\norm{x}^2\qquad(x\in B_1).
\label{eq:Wmargin}
\end{equation}
Spatial derivative estimates for flows and converse Lyapunov functions are studied in~\cite{PeetDerivatives2009}. The short bounds needed here follow directly from the variational equations and \eqref{eq:extension-M}: for all $t\ge0$,
\begin{equation}
\norm{D\Phi_t}_\infty\le e^{Mt},\qquad
\norm{D^2\Phi_t}_\infty\le e^{2Mt}-e^{Mt}\le e^{2Mt}.
\label{eq:flow-C2}
\end{equation}
For the second estimate, apply variation of constants to the forcing
$D^2F(\Phi_t)[D\Phi_t,D\Phi_t]$ and integrate
$\int_0^t e^{M(t-u)}M e^{2Mu}\,du$. No third derivative of the flow is needed.

\paragraph{A first-derivative Bernstein estimate.}
For a $C^2$ map $G:[-1,1]^n\to\R^n$, let $B_qG$ denote its componentwise tensor Bernstein approximation, of coordinate degree $q\ge1$. Then
\begin{equation}
\norm{D(B_qG-G)}_{\infty,[-1,1]^n}
\le 4n\norm{D^2G}_{\infty,[-1,1]^n}\,q^{-1/2}.
\label{eq:bernstein-C1}
\end{equation}
Here and below the norm of a derivative is its induced Euclidean operator norm. To verify \eqref{eq:bernstein-C1}, put $y=(x+\mathbf 1)/2$ and $\widetilde G(y)=G(2y-\mathbf 1)$. For a derivative in coordinate $j$, let the independent random variables $Y_i$ have binomial distributions with parameters $(q,y_i)$ for $i\ne j$ and $(q-1,y_j)$ for $i=j$. The forward-difference formula is
\[
\partial_j B_q\widetilde G(y)
=\mathbb E\int_0^1\partial_j\widetilde G((Y+v e_j)/q)\,dv.
\]
The expected distance of $(Y+v e_j)/q$ from $y$ is at most
$\sqrt n/(2\sqrt q)+1/q$, by the variance bound and the displacement of its mean. Since $\norm{D^2\widetilde G}_\infty\le4\norm{D^2G}_\infty$, returning to $x$ bounds each column of the derivative error by
$(\sqrt n+2)\norm{D^2G}_\infty q^{-1/2}$. Its operator norm is at most $\sqrt n$ times this bound, which is at most the right side of \eqref{eq:bernstein-C1}.

\paragraph{An SOS polynomial with quantitative margins.}
Set
\begin{equation}
\delta=\frac{1}{16T(K+E+1)},\qquad
q=\left\lceil\bigl[64nT E^2(K+E+1)\bigr]^2\right\rceil,
\qquad
P_t(x)=B_q\Phi_t(x)-B_q\Phi_t(0).
\label{eq:SOS-q}
\end{equation}
Equations \eqref{eq:flow-C2}--\eqref{eq:bernstein-C1} imply, uniformly for $0\le t\le T$,
\begin{equation}
\norm{D(P_t-\Phi_t)(x)}\le\delta,\qquad
\norm{P_t(x)-\Phi_t(x)}\le\delta\norm{x}
\quad(x\in[-1,1]^n).
\label{eq:SOS-error}
\end{equation}
The second inequality follows by integrating along the segment from zero to $x$, using $P_t(0)=\Phi_t(0)=0$. Define
\begin{equation}
S(x)=\int_0^T\norm{P_t(x)}^2\,dt,\qquad
V(x)=\frac1{16}\norm{x}^2+S(x).
\label{eq:SOS-V}
\end{equation}
This is an actual SOS polynomial over the reals, not merely a limit of such polynomials. Indeed, let $m(x)$ be the vector of the $(q+1)^n-1$ nonconstant monomials whose coordinate degrees are at most $q$. Write $P_t(x)=A(t)m(x)$, with $A(t)$ continuous in $t$. Then
\[
S(x)=m(x)^\top\!\left(\int_0^T A(t)^\top A(t)\,dt\right)m(x).
\]
The matrix in parentheses is positive semidefinite. Its factorization gives a finite SOS representation; the quadratic term can be included in the same Gram matrix. Thus $V$ is SOS of total degree at most $2nq$, is a sum of at most $(q+1)^n-1$ squares, and satisfies
\begin{equation}
V(x)\ge\frac1{16}\norm{x}^2\qquad(x\in\R^n).
\label{eq:SOS-globalpositive}
\end{equation}

For $x\in B_1$, the exponential estimate gives $\norm{\Phi_t(x)}\le K\norm{x}$, and \eqref{eq:flow-C2} gives $\norm{D\Phi_t(x)}\le E$. Writing $\Delta_t=P_t-\Phi_t$ and using
\[
(DP_t)^\top P_t-(D\Phi_t)^\top\Phi_t
=(D\Delta_t)^\top\Phi_t+(DP_t)^\top\Delta_t
\]
yields
\begin{equation}
\norm{D(S-W)(x)}
\le 2T\delta(K+E+\delta)\norm{x}
\le\frac18\norm{x}.
\label{eq:SOS-Lie-error}
\end{equation}
Here $\delta\le1$ was used in the final inequality. Since $\norm{f(x)}\le\norm{x}$, equations \eqref{eq:Wmargin}, \eqref{eq:SOS-V}, and \eqref{eq:SOS-Lie-error} give
\begin{equation}
\mathcal L_f V(x)
\le\left(-\frac34+\frac18+\frac18\right)\norm{x}^2
=-\frac12\norm{x}^2\qquad(x\in B_1).
\label{eq:SOS-Lie}
\end{equation}
Consequently $V$ is a strict Lyapunov function on $B_1$, globally positive definite and coercive, and SOS. These global positivity properties do not assert global decrease.

\paragraph{Degree and rescaling.}
Because $E\ge1$, $K+E+1\le(K+2)E$, and hence
\[
q\le2[64n(K+2)T]^2e^{6MT}.
\]
Since $T\le(1+\log(2K))\chi$ for $\chi\ge1$, there is $C_{n,d,K}>0$ such that
\begin{equation}
\deg V\le2nq\le\exp\bigl(C_{n,d,K}(1+\chi)\bigr).
\label{eq:SOS-degree}
\end{equation}
Returning to the original coordinates with $\widehat V(z)=R^2V(z/R)$ preserves the SOS property and the degree, and gives the useful margins
\begin{equation}
\widehat V(z)\ge\frac1{16}\norm{z}^2\quad(z\in\R^n),\qquad
\mathcal L_f\widehat V(z)\le-\frac L2\norm{z}^2\quad(z\in B_R).
\label{eq:SOS-original-margins}
\end{equation}
This proves the single-exponential bound for SOS Lyapunov functions, and therefore for unrestricted polynomial Lyapunov functions. It does not bound the degree of SOS multipliers used to certify the regional Lie-derivative inequality.

\section{A general degree lower bound from reachability}
\label{sec:reachability}
The lower-bound construction will be separated from its algebraic consequence.
Only exact trajectory comparisons and a bound on the number of zeros of a
restricted certificate are needed for the latter. No assumption on the
coefficients, conditioning, order of vanishing, or quantitative decrease
margin of the certificate enters this argument.

\begin{proposition}[Alternating reachability and polynomial degree]
\label{prop:alternating}
Let $f$ be a continuously differentiable vector field, and let $\Omega$ be a
set on which a polynomial $V$ has strictly negative Lie derivative away from
the origin. Let $J=[a,b]$ with $b-a<2\pi$, and let
$\gamma_+,\gamma_-:J\to\Omega\setminus\{0\}$ have coordinate functions that
are real trigonometric polynomials of degree at most $s\ge1$.
Suppose there are $M\ge1$ pairwise disjoint open subintervals
$J_1,\ldots,J_M\subset(a,b)$ such that, for every $j$, there are
$\alpha_j,\beta_j\in J_j$ and positive times $\tau_j^+,\tau_j^-$ satisfying
\[
 \phi_{\tau_j^+}(\gamma_+(\alpha_j))=\gamma_-(\alpha_j),
 \qquad
 \phi_{\tau_j^-}(\gamma_-(\beta_j))=\gamma_+(\beta_j).
\]
Assume that each of these trajectory segments lies in
$\Omega\setminus\{0\}$. Then
\[
 \deg V\ge \left\lceil\frac{M}{2s}\right\rceil.
\]
In particular, this applies to every strict polynomial Lyapunov function on
$\Omega$ whenever the stated reachability relations hold.
\end{proposition}

\begin{proof}
Write $D=\deg V$ and
$q(\theta)=V(\gamma_+(\theta))-V(\gamma_-(\theta))$.
Strict decrease along the two positive-time trajectory segments gives
$q(\alpha_j)>0$ and $q(\beta_j)<0$. Thus $q$ is not identically zero and
has a zero strictly between $\alpha_j$ and $\beta_j$ in each $J_j$.
These are $M$ distinct zeros. Composition shows that $q$ is a
trigonometric polynomial of degree at most $sD$. Multiplication by
$e^{isD\theta}$ represents it as a nonzero ordinary polynomial in
$e^{i\theta}$ of degree at most $2sD$. Since $e^{i\theta}$ is injective
on $J$, there are at most $2sD$ distinct zeros there. Consequently
$M\le2sD$.
\end{proof}

\begin{remark}[The underlying comparison principle]
The same proof applies to any certificate family for which the nonzero
restricted difference $V\circ\gamma_+-V\circ\gamma_-$ has at most
$Z(D)$ zeros: opposite reachability in $M$ disjoint intervals forces
$Z(D)\ge M$. For ordinary polynomial parameterizations of degree at
most $s$, one obtains $\deg V\ge\lceil M/s\rceil$, since the restricted
difference is then an ordinary polynomial of degree at most $sD$.
This is an algebraic consequence of the reachability assumptions; the
subsequent construction supplies those assumptions for exponentially
many intervals while preserving uniform exponential stability.
\end{remark}

\begin{corollary}[Rational Lyapunov functions]
\label{cor:rational-reachability}
Under the reachability assumptions of Proposition~\ref{prop:alternating},
let $V=P/Q$ be a differentiable rational function with strictly negative
Lie derivative on the indicated trajectory segments. If $Q$ is nonvanishing on
$\gamma_+(J)\cup\gamma_-(J)$, then
\[
 \deg P+\deg Q\ge\left\lceil\frac{M}{2s}\right\rceil,
 \qquad
 \max\{\deg P,\deg Q\}\ge
 \left\lceil\frac{M}{4s}\right\rceil.
\]
The denominator condition is required only on the two comparison curves; the rational function must be differentiable along the indicated trajectory segments.
\end{corollary}

\begin{proof}
The numerator of the restricted difference is
\[
 h(\theta)=P(\gamma_+(\theta))Q(\gamma_-(\theta))
          -P(\gamma_-(\theta))Q(\gamma_+(\theta)).
\]
The product of the two denominator values is continuous and nonzero on the connected interval $J$, and hence has constant sign. Thus $h$ has opposite signs at the two comparison parameters in each $J_j$, regardless of that constant sign. It is a nonzero trigonometric polynomial of degree at most
$s(\deg P+\deg Q)$. The same zero count gives the first inequality,
and $\deg P+\deg Q\le2\max\{\deg P,\deg Q\}$ gives the second.
\end{proof}

\section{Exponentially hard stable polynomial systems}
\label{sec:lower}
We now realize Proposition~\ref{prop:alternating} with exponentially many comparison intervals. The construction has four steps: a fixed polynomial base flow gives two crossing strips; finite-itinerary branching gives exponentially many parameter intervals; a slow variable reverses the internal evolution exactly inside a globally exponentially stable field; and equal-radius returns provide the opposite comparisons required by the proposition. The same base dynamics admits two polynomial realizations, with dimension--degree pairs $(8,103)$ and $(102,9)$.

\subsection{A polynomial base flow with two crossing strips}
Let $J(v_1,v_2)=(-v_2,v_1)$, let $e_1,e_3$ be coordinate unit vectors of $\R^3$, and use $\times$ for the cross product. Set
\begin{equation}
h=1/100,\quad m=48,\quad Z_m=4^{-m}\binom{2m}{m},\quad
P_\pm(v)=Z_m^{-1}\left(\frac{1\pm v}{2}\right)^m.
\label{eq:kernel}
\end{equation}
Define $\Theta(a)=8h-16a^2/h$ and
\begin{equation}
H(c,x,w)=P_+(4wc_2)\Theta(x_1)(e_1\times x)
 +P_-(4wc_2)\frac\pi2(e_3\times x).
\label{eq:H}
\end{equation}
In base time $u$, consider the autonomous polynomial system
\begin{equation}
c'=2\pi Jc,\qquad x'=H(c,x,w),\qquad w'=0,
\quad c\in\R^2,\ x\in\R^3,\ w\in\R.
\label{eq:base}
\end{equation}
It preserves $\norm{c},\norm{x},w$, and its flow exists for all positive and negative times. On the slice $w=1/2$, $c(0)=(1/2,0)$, $\norm{x}=1/2$, the scalar input $4wc_2$ is $\sin(2\pi u)$. The clock returns to its initial phase at every integer $u$, so the same time-one map $\mathcal P$ acts on $x$ in each unit step.

Use the north chart $x_1=hX$, $x_2=hY$, $x_3=(1/4-h^2(X^2+Y^2))^{1/2}$. Write $Q=[-1,1]^2$ and
\[
I_+=[2/5,9/10],\qquad I_-=[-9/10,-2/5].
\]

\begin{lemma}[Two-strip map]\label{lem:map}
For inputs in $Q$, the trajectory over a unit step stays in the north chart. The chart coordinates of the endpoint satisfy
\begin{equation}
|\mathcal P_1-(4-8X^2-Y)|<1/32,\qquad |\mathcal P_2-X|<1/100.
\label{eq:henon}
\end{equation}
If both endpoints belong to $Q$, then $|x_1(u)|\le3h$ throughout the step. If, in addition, their first chart coordinates both belong to $I_+$ (respectively, $I_-$), then $x_1(u)\ge h/3$ (respectively, $x_1(u)\le-h/3$) throughout.
\end{lemma}
\begin{proof}
Over one period the controls $P_\pm(\sin2\pi u)$ are nonnegative and integrate to one, by integration of a translate of $\cos^{2m}(\pi u)$. Since $Z_m\ge1/(2m+1)$, the control $P_+$ is at most $e_m=(2m+1)2^{-m}$ on the second half-period, and $P_-$ is at most $e_m$ on the first half-period. Truncate each control to its corresponding half-period and renormalize its integral to one. Each control changes by at most $2e_m$ in $L^1[0,1]$.

The ideal flow with these truncated controls first rotates about $e_1$ by $\Theta(x_1)$, preserving $x_1$, and then rotates about $e_3$ by $\pi/2$. Partial rotations have fractions of the total angle in $[0,1]$. Every transition between two times of this ideal flow is Lipschitz with constant at most $1+8/h$ on the ball of radius $1/2$: the shear has the form of a rotation by $v\Theta(x_1)$, $0\le v\le1$, with $|\Theta'|\le16/h$, and the other rotation is an isometry. The two controlled vector fields on the sphere of radius $1/2$ have norms at most 201 and 1. The actual and ideal trajectories from the same initial point therefore differ, at every time of the step, by at most
\begin{equation}
(1+8/h)2e_m(201+1)<h/100.
\label{eq:controlerror}
\end{equation}
To justify this bound, fix a terminal time $v$ and differentiate the ideal transition from $(u,x(u))$ to $v$ with respect to $u$, where $x(u)$ is the actual trajectory. The derivative equals the spatial derivative of that transition applied to the difference of the two controlled vector fields. Integrating on the two sides of the switching time yields \eqref{eq:controlerror}. The estimate is local to a unit step; no error from previous steps is propagated.

For $b=4-8X^2$, the ideal shear angle is $2hb$ and $|b|\le4$ on $Q$. The ideal endpoint has coordinates
\[
X_{\mathrm{id}}'=-Y\cos(2hb)+(x_3/h)\sin(2hb),\qquad
Y_{\mathrm{id}}'=X.
\]
Using $|1-2x_3|\le8h^2$, $|1-\cos v|\le v^2/2$, and $|\sin v-v|\le|v|^3/6$ gives $|X_{\mathrm{id}}'-(b-Y)|\le107h^2$. Throughout the ideal shear, the initial $x_3\ge\sqrt{1/4-2h^2}$, the angle has magnitude at most $8h$, and $|x_2(0)|\le h$; hence $x_3>0.49$. The final rotation preserves $x_3$. Together with \eqref{eq:controlerror}, these estimates prove the chart and endpoint assertions.

During the ideal final rotation, $x_1/h=X\cos v+X_{\mathrm{id}}'\sin v$ for $0\le v\le\pi/2$. When the actual endpoints belong to $Q$, $|X|\le1$ and $|X_{\mathrm{id}}'|\le1.01$. When both are in the positive strip, $X\ge0.4$ and $X_{\mathrm{id}}'\ge0.39$; the analogous negative-strip bounds are $X\le-0.4$ and $X_{\mathrm{id}}'\le-0.39$. During the ideal shear, $x_1/h=X$. The error \eqref{eq:controlerror} transfers these bounds to the actual flow, giving the remaining assertions.
\end{proof}

\begin{figure}[tb]
 \centering
 \includegraphics[width=\linewidth]{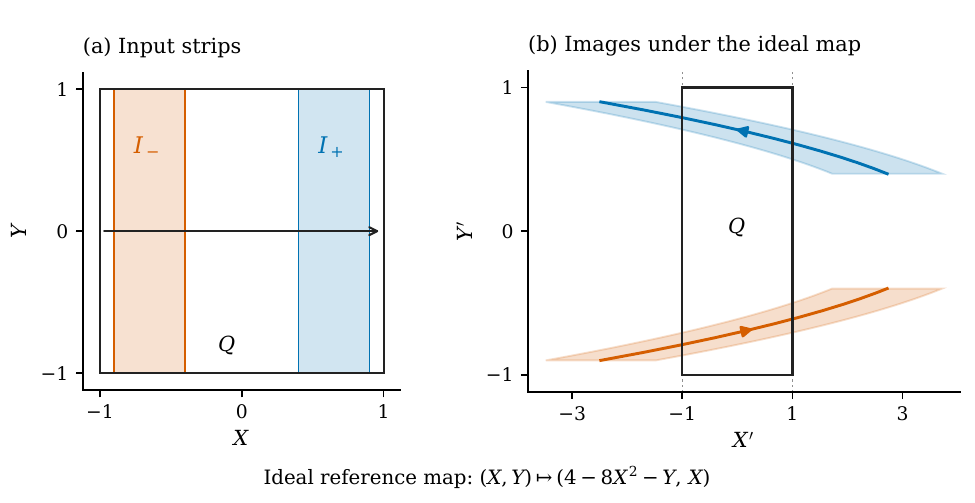}
 \caption{Two crossing strips for the ideal reference map $(X,Y)\mapsto(4-8X^2-Y,X)$. Both strip images cross $Q$ while remaining in its vertical range. Lemma~\ref{lem:map} proves a uniform perturbation estimate for the actual time-one map, sufficient to preserve these strict crossing inequalities.}
 \label{fig:strips}
\end{figure}

\begin{lemma}[Exponential branching]\label{lem:branch}
Start from the chart path $(X,Y)=(t,0)$, $-1\le t\le1$. For every integer $j\ge0$, there are $2^j$ closed parameter subintervals with pairwise disjoint interiors, indexed by words of $j$ signs. On the interval for a word, all integer-time states at times $i<j$ belong to $Q$, with $X_i$ in the strip corresponding to its $i$th sign (numbering from zero). The image path at time $j$ lies in $Q$ and connects its two vertical sides. Each interval admits both one-symbol extensions.
\end{lemma}
\begin{proof}
The initial path has the asserted crossing property. On either strip $I_\pm\times[-1,1]$, \eqref{eq:henon} implies $|\mathcal P_2|<0.91$. At $|X|=2/5$ the first output coordinate is greater than 1 for all $|Y|\le1$, while at $|X|=9/10$ it is less than $-1$. A continuous path connecting the vertical sides of $Q$ contains a subpath crossing each strip, entirely within that strip: take the last hit of the entry edge before the first hit of the opposite edge. The two subpaths have disjoint parameter intervals. Their images each cross the full horizontal range of $Q$ while remaining within its vertical range. Trimming each image between the two vertical sides yields another path with the crossing property inside $Q$. Induction proves the assertion. This is a direct finite-itinerary strip argument of the type used in H\'enon symbolic dynamics~\cite{DN1979}; no conjugacy or hyperbolicity theorem is required. Figure~\ref{fig:strips} illustrates the ideal reference map.
\end{proof}

\subsection{Embedding the base flow in a globally stable polynomial field}
Let the unit direction $\xi=(p,c,x,w)\in S^7\subset\R^8$ consist of two planar coordinates $p,c$, a three-dimensional coordinate $x$, and a scalar $w$. Fix $K>1$ and an integer $N\ge1$. Put
\begin{equation}
\omega=N^{-1},\quad \eta=\min\{1/64,\log(K)/(2\pi)\},\quad d_0=2m+5=101.
\label{eq:rates}
\end{equation}
Define
\begin{align}
T_\omega(\xi)&=(\omega Jp,\ 8p_1p_2\,2\pi Jc,\ 8p_1p_2 H(c,x,w),\ 0),\notag\\
a_\omega(\xi)&=2\eta\omega p_2x_1,\qquad U_\omega(\xi)=T_\omega(\xi)+a_\omega(\xi)\xi.
\label{eq:angular}
\end{align}
The field $T_\omega$ is tangent to the sphere by orthogonality of each active component to its own coordinate vector. All monomials of $U_\omega$ have odd total degree at most $d_0$, since $4wc_2$ and $\Theta(x_1)$ contain only monomials of even total degree. Thus for $r=\norm{z}$ the homogenization
\begin{equation}
G_\omega(z)=r^{d_0}U_\omega(z/r)\quad(r>0),\qquad G_\omega(0)=0
\label{eq:homogenize}
\end{equation}
is a homogeneous polynomial field: each degree-$j$ term is multiplied by the integer power $(z^\top z)^{(d_0-j)/2}$.

Set
\begin{equation}
g_*=(7/16)4^{-(d_0-1)},\quad \kappa=\frac{g_*\eta h}{16\pi},\quad
\varepsilon=\kappa\omega,\qquad f_N(z)=(1-r^2)G_\omega(z)-\varepsilon z.
\label{eq:hardfield}
\end{equation}
The degree is at most 103. Only scalar rates change with $N$; the state dimension, vector-field degree and ball are fixed.

\begin{lemma}[Uniform exponential stability]\label{lem:stability}
The unit ball is forward invariant for $f_N$, and for all $z\in\R^8$ and $t\ge0$,
\begin{equation}
\norm{\phi_t(z)}\le e^{2\pi\eta}e^{-\varepsilon t}\norm{z}\le Ke^{-\varepsilon t}\norm{z}.
\label{eq:globalexp}
\end{equation}
The optimal exponential rate at this overshoot is $\varepsilon$.
\end{lemma}
\begin{proof}
On $r=1$, the radial derivative is $-\varepsilon$, proving invariance. For a nonzero solution introduce signed angular time $\sigma$ by $\dot\sigma=(1-r^2)r^{d_0-1}$ and $\sigma(0)=0$. Then $\xi$ is the complete sphere flow of $T_\omega$ at time $\sigma$, and
\begin{equation}
\log\frac{r(t)}{r(0)}=-\varepsilon t+\int_0^{\sigma(t)}a_\omega(\xi(v))\,dv.
\label{eq:radial}
\end{equation}
These identities follow by differentiating $z=r\xi$ and remain valid at the boundary and across signed-time reversals. Nonzero trajectories cannot reach zero in finite time by uniqueness.

In angular time, $p$ rotates at speed $\omega$. The internal coordinates $(c,x,w)$ follow the complete base flow \eqref{eq:base} evaluated at signed base time $\int_0^\sigma 8p_1(v)p_2(v)\,dv$. Over any interval of length $\pi/\omega$, the integral of this base-time velocity is zero. Hence the internal coordinates return exactly and $p$ changes sign. Consequently $a_\omega(\xi(\sigma+\pi/\omega))=-a_\omega(\xi(\sigma))$ for every initial direction; if $p=0$, the source is zero. Moreover, $|a_\omega|\le\eta\omega$ on the sphere, since $2|p_2x_1|\le1$. Its integral over every full period $2\pi/\omega$ vanishes, and its primitive is bounded in absolute value by $2\pi\eta$ for every real $\sigma$. Equation \eqref{eq:radial} gives \eqref{eq:globalexp}, even outside the unit ball where signed angular time may decrease. This uniform bound excludes finite-time escape. Finally $Df_N(0)=-\varepsilon I$, so differentiating the flow estimate at zero excludes any larger decay rate with finite overshoot.
\end{proof}

\paragraph{A uniform Lipschitz bound.}
For explicit constants, let
\begin{equation}
B=(2m+1)3^m,\quad M_L=2000(m+1)B/h,\quad L_*=(d_0+4)M_L+1.
\label{eq:Lstar}
\end{equation}
Then $L_N:=\max_{B_1}\norm{Df_N}\le L_*$. Indeed, on the unit ball in $\xi$, $|4wc_2|\le2$ and its gradient norm is at most 4. The two kernel values and their gradient norms are bounded by $B$ and $4mB$, respectively. Corresponding bounds for $\Theta$ are $17/h$ and $32/h$. Applying the product rule in \eqref{eq:H} gives $\norm{H}\le20B/h$ and $\norm{DH}\le140(m+1)B/h$. Since $|8p_1p_2|\le4$ and its gradient norm is at most 8, \eqref{eq:angular} gives $\max(\norm{U_\omega},\norm{DU_\omega})\le M_L$. The polar differentiation formula in \eqref{eq:homogenize} then gives $\norm{DG_\omega(z)}\le r^{d_0-1}(d_0+1)M_L$. Substitution in \eqref{eq:hardfield}, using $\varepsilon\le1$, proves the claimed bound.

\subsection{Exact half-turn comparisons}
Consider two arcs of initial physical states, parameterized by $-1\le t\le1$:
\begin{equation}
\begin{aligned}
r_0&=1/2,\\
x(t)&=(ht,0,\sqrt{1/4-h^2t^2}),\\
Z_\pm(t)&=r_0\big((\pm1/2,0),(1/2,0),x(t),1/2\big).
\end{aligned}
\label{eq:arcs}
\end{equation}
The direction in parentheses has norm one. In this subsection $t$ is an initial-condition parameter, not physical time. Let $x_1(u;t)$ denote the first coordinate of the base solution from \eqref{eq:arcs}, and $R_\pm(t)$ the radius after the first half-turn of the slow rotation from $Z_\pm(t)$.

\begin{figure}[tb]
 \centering
 \includegraphics[width=\linewidth]{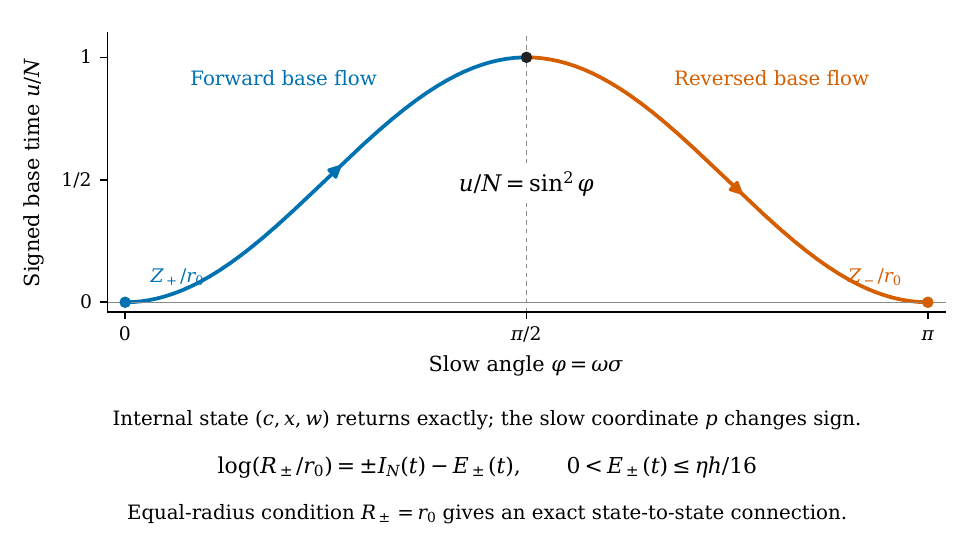}
 \caption{Exact internal reversal during a slow half-turn. The signed base time $u=N\sin^2\varphi$ first increases to $N$ and then returns to zero. This restores the internal coordinates and reverses the slow coordinate. The additional equal-radius condition, obtained by an intermediate-value argument, is what makes the endpoints exactly $Z_+$ and $Z_-$.}
 \label{fig:return}
\end{figure}

\begin{lemma}[Half-turn identity]\label{lem:return}
Both half-turns occur in finite physical time for every $t\in[-1,1]$. Their endpoint directions are exactly $Z_\mp(t)/r_0$, and their radii satisfy
\begin{align}
\log(R_\pm(t)/r_0)&=\pm I_N(t)-E_\pm(t),&0<E_\pm(t)\le\eta h/16,\label{eq:return}\\
I_N(t)&=\eta\int_0^N\frac{x_1(u;t)}{N\sqrt{1-u/N}}\,du.\label{eq:IN}
\end{align}
The functions $I_N,E_+,E_-$ are continuous.
\end{lemma}
\begin{proof}
In angular time write $\varphi=\omega\sigma$, measured from the initial phase. On either arc, $8p_1p_2=\sin(2\varphi)$; thus the signed base time is exactly $u=N\sin^2\varphi$. During $0\le\varphi\le\pi$, the base flow runs forward to time $N$ and reverses to time zero, while $p$ changes sign (Figure~\ref{fig:return}). The radial source integral over the half-turn in \eqref{eq:radial} is
\[
\pm\eta\int_0^\pi\sin\varphi\,x_1(N\sin^2\varphi;t)\,d\varphi=\pm I_N(t),
\]
by substituting on the two halves of $[0,\pi]$ separately. The weight in \eqref{eq:IN} has total mass two.

As long as $1/4\le r\le3/4$, we have $\dot\sigma\ge g_*$. Up to the first half-turn or first exit from this shell, the elapsed physical time is at most $\pi/(\omega g_*)$. The damping contribution is therefore at most $\varepsilon\pi/(\omega g_*)=\eta h/16$, and the magnitude of the integrated radial source is at most $\pi\eta$. By \eqref{eq:radial},
\[
r_0e^{-\pi\eta-\eta h/16}\le r\le r_0e^{\pi\eta}.
\]
Both bounds lie strictly inside the shell, since $\eta\le1/64$. An exit is thus impossible, and the half-turn is completed in finite time. With $T_\pm(t)$ its physical duration, set $E_\pm(t)=\varepsilon T_\pm(t)>0$. The identities and bounds follow. For continuity, solve in angular time on this shell, where $dt_{\mathrm{phys}}/d\sigma$ is smooth and bounded, over a common finite interval. Alternatively, continuity of $I_N$ follows from continuous dependence in the base flow and the integrable weight in \eqref{eq:IN}.
\end{proof}

\begin{lemma}[Opposite radial gains]\label{lem:gains}
Let $j=\lfloor N/128\rfloor$. Every length-$j$ parameter interval of Lemma~\ref{lem:branch} contains two parameters $t_+,t_-$ such that
\begin{equation}
I_N(t_+)\ge\eta h/2,\qquad I_N(t_-)\le-\eta h/2.
\label{eq:gains}
\end{equation}
\end{lemma}
\begin{proof}
Extend the length-$j$ word by $N-j+1$ positive signs using Lemma~\ref{lem:branch}, and choose any parameter in the resulting interval. All integer-time states at $0,\ldots,N$ lie in $Q$; those at $j,\ldots,N$ have first coordinate in $I_+$. Lemma~\ref{lem:map} gives $|x_1(u;t)|\le3h$ on $[0,N]$ and $x_1(u;t)\ge h/3$ on $[j,N]$. The weight of the uncontrolled prefix is
\[
W_j=\int_0^j\frac{du}{N\sqrt{1-u/N}}=2(1-\sqrt{1-j/N})\le2j/N\le1/64.
\]
Thus $I_N/\eta\ge h[(2-W_j)/3-3W_j]>h/2$. Extending instead by negative signs gives $x_1(u;t)\le-h/3$ on the suffix and the opposite gain bound.
\end{proof}

\subsection{Counting exact zeros}
Let $V$ be any strict polynomial Lyapunov function of degree $D$ for $f_N$ on the unit ball. Consider the difference on the two arcs:
\begin{equation}
Q_V(t)=V(Z_+(t))-V(Z_-(t)).
\label{eq:QV}
\end{equation}
On each of the $2^j$ prefix intervals take $t_+,t_-$ as in \eqref{eq:gains}. By continuity there is an intermediate parameter $t_c$ with $I_N(t_c)=0$. Equation \eqref{eq:return} implies that at $t_c$ both half-turns end at a radius strictly smaller than $r_0$. At $t_+$, the positive-phase half-turn ends at a radius strictly larger than $r_0$; at $t_-$ the negative-phase half-turn does so. Therefore there exists a parameter strictly between $t_+$ and $t_c$ with $R_+=r_0$, and another strictly between $t_-$ and $t_c$ with $R_-=r_0$.

The corresponding trajectories join $Z_+$ exactly to $Z_-$ at the first parameter and $Z_-$ exactly to $Z_+$ at the second, by Lemma~\ref{lem:return}. These segments lie in the punctured unit ball and take positive physical time. Strict Lyapunov decrease implies $Q_V>0$ and $Q_V<0$, respectively. The difference has a zero strictly inside each prefix interval and is not identically zero. Crucially, the comparison does not assume radial monotonicity of $V$ or a uniform lower bound on its decrease margin.

Reparameterize the arcs by $t=\sin\theta/(2h)$ on $|\theta|\le\arcsin(2h)$. Then $x(t)=(\sin\theta,0,\cos\theta)/2$, and all other coordinates are constant. The arcs are trigonometric polynomial curves of degree one on an interval of length less than $2\pi$. The two comparison parameters lie in the interior of each prefix interval. Applying Proposition~\ref{prop:alternating} with $s=1$ and $M=2^j$ gives
\begin{equation}
D\ge 2^{\lfloor N/128\rfloor-1}.
\label{eq:exponentialN}
\end{equation}

By Lemma~\ref{lem:stability} and \eqref{eq:Lstar}, $L_N/\lambda_N\le L_*N/\kappa$. For any $\chi\ge1024L_*/\kappa$, take $N=\lfloor\kappa\chi/L_*\rfloor$. Then $f_N$ lies in the class of budget $\chi$, and \eqref{eq:exponentialN} gives
\begin{equation}
D^{\mathrm{inv}}_{8,103,1,K}(\chi)\ge\exp(c_K\chi),\qquad
c_K=\frac{\kappa\log2}{256L_*},\quad \chi_K=\frac{1024L_*}{\kappa}.
\label{eq:explicitlower}
\end{equation}
Indeed, for $X=\kappa\chi/L_*\ge1024$, $\lfloor\lfloor X\rfloor/128\rfloor-1\ge X/256$. The constants are conservative, but positive and independent of $N$. For larger dimensions append zero angular velocities for the extra coordinates in $T_\omega$, apply the radial term to the full direction, and use the full Euclidean norm in \eqref{eq:homogenize}--\eqref{eq:hardfield}. The same stability and derivative bounds hold, and the eight-dimensional coordinate subspace is invariant, retaining the degree obstruction by restriction. For arbitrary $R>0$, the field $z\mapsto R f_N(z/R)$ transports the example to $B_R$, preserving $L_N$, the rate and the degree. This proves the first lower-bound range of Theorem~\ref{thm:regional}.

\subsection{A degree-nine realization}
\label{sec:degree9}
The high degree of the eight-dimensional construction comes from the polynomial clock controls in \eqref{eq:kernel}. A Fourier realization reduces this degree at the expense of dimension. Expand
\[
P_\pm(\sin2\pi u)=1+\sum_{\ell=1}^m\big[a_{\ell,\pm}\cos(2\pi\ell u)+b_{\ell,\pm}\sin(2\pi\ell u)\big].
\]
Their mean is one and they are nonnegative; every real Fourier coefficient in the sum thus has absolute value at most two. Replace the base clock pair $c$ by $m$ pairs $c^{(\ell)}$ with $(c^{(\ell)})'=2\pi\ell Jc^{(\ell)}$. In \eqref{eq:H}, replace $P_\pm(4wc_2)$ by the even-degree polynomial
\begin{equation}
1+4\sqrt m\,w\sum_{\ell=1}^m\big[a_{\ell,\pm}c_1^{(\ell)}+b_{\ell,\pm}c_2^{(\ell)}\big].
\label{eq:fourier}
\end{equation}
On the test arcs, use $c^{(\ell)}(0)=(1/(2\sqrt m),0)$ for each $\ell$. Their squared norms sum to $1/4$, and with $w=1/2$, \eqref{eq:fourier} reproduces the original control at every base time. The two-strip and branching estimates therefore remain valid. Away from the test arcs each clock pair still preserves its norm, and all internal states still return after each slow half-turn because their common signed base time returns exactly. Lemma~\ref{lem:stability} and the half-turn comparisons apply unchanged with the new homogenization degree.

The polynomial $H$ now has degree at most five. The factor $8p_1p_2$ requires homogenization only to $d_0=7$, so the ball factor in \eqref{eq:hardfield} gives total degree at most nine. The dimension is $2+2m+3+1=102$. For explicit constants use \eqref{eq:hardfield}, \eqref{eq:Lstar} and \eqref{eq:explicitlower} with $d_0=7$ and $B=100(m+1)$. To check the derivative bound, the Fourier coefficient vector has norm at most $2\sqrt{2m}$. Each replacement quadratic and its gradient are bounded on the unit ball by $1+12m$ and $12m$, respectively, and the stacked base rotations have operator norm $2\pi m$. These estimates fit in $M_L$ by the same product rule. The arcs still have only two varying sine and cosine coordinates. Thus the zero-counting argument gives exactly \eqref{eq:exponentialN} and a bound of the form \eqref{eq:explicitlower} in dimension 102 and degree nine. Extension to larger dimensions, degree budgets and radii proceeds as before. Taking the smaller positive lower-bound constant and the larger threshold across the two realizations gives common constants in Theorem~\ref{thm:regional}. Together with Section~\ref{sec:upper}, this completes its proof.

\subsection{The intrinsic stability ratio and rational certificates}
\label{sec:intrinsic}
The dependence on $N$ is not an artifact of a loose Lipschitz estimate
or a nonoptimal choice of decay rate. In the eight-dimensional
realization, consider the unit vector
\[
 \xi_* = \big((1/2,1/2),(1/2,0),(0,0,0),1/2\big).
\]
At this point $a_\omega(\xi_*)=0$, and the $c_2$ component of
$G_\omega(\xi_*)=U_\omega(\xi_*)$ equals $2\pi$, independently of $N$.
Differentiating $f_N(z)=(1-\norm{z}^2)G_\omega(z)-\varepsilon z$
in the unit radial direction at $\xi_*$ gives
\[
 Df_N(\xi_*)\xi_*=-2G_\omega(\xi_*)-\varepsilon\xi_*.
\]
Its $c_2$ component is $-4\pi$. Therefore the actual Lipschitz constant
satisfies
\[
 4\pi\le L_N:=\max_{B_1}\norm{Df_N}\le L_*.
\]
For the degree-nine realization, use the same vector with only
$c^{(1)}=(1/2,0)$ nonzero among the clock pairs. The identical calculation
again gives $L_N\ge4\pi$. Since $d_0>1$ in both realizations,
$Df_N(0)=-\varepsilon I$. Any exponential estimate with finite overshoot
and rate $\lambda$ therefore implies
$e^{-\varepsilon t}\le K'e^{-\lambda t}$ for all $t\ge0$, and hence
$\lambda\le\varepsilon$. Lemma~\ref{lem:stability} attains
$\varepsilon=\kappa/N$ with the prescribed overshoot bound. Thus,
writing $\lambda_{\mathrm{opt},K}(f_N)$ for the largest admissible rate
with overshoot at most $K$,
\[
 \lambda_{\mathrm{opt},K}(f_N)=\frac{\kappa}{N},\qquad
 \frac{4\pi}{\kappa}N
 \le \chi_N:=\frac{L_N}{\lambda_{\mathrm{opt},K}(f_N)}
 \le\frac{L_*}{\kappa}N.
\]
In particular $\chi_N=\Theta_K(N)$, and the exponential degree lower
bound holds in the intrinsic stability ratio of the instances.
The notation $\Theta_K$ here suppresses the choice between the two
fixed realizations, whose constants $\kappa,L_*$ differ.

\begin{corollary}[Exponential complexity for rational certificates]
\label{cor:rational-hard}
For either hard family, every rational function $V=P/Q$ with $Q$ nonvanishing on $B_1\setminus\{0\}$, $V>0$ and $\Lie V<0$ there, and a continuous extension satisfying $V(0)=0$, satisfies
\[
 \deg P+\deg Q\ge2^{\lfloor N/128\rfloor-1}.
\]
Consequently, in the fixed dimension--degree classes of
Theorem~\ref{thm:regional}, the worst-case minimum of
$\deg P+\deg Q$ over such rational Lyapunov representations has order
$\exp(\Theta(\chi))$. The same conclusion holds if rational degree
is defined as $\max\{\deg P,\deg Q\}$.
\end{corollary}

\begin{proof}
Both comparison curves and every comparison trajectory lie in the punctured unit ball. The denominator is therefore nonvanishing on the curves, and the differentiability condition holds on the trajectory segments. Apply
Corollary~\ref{cor:rational-reachability} to the same degree-one arcs
and $2^{\lfloor N/128\rfloor}$ comparison intervals. The relation
$L_N/\lambda_N\le L_*N/\kappa$ gives the budget lower bound by the
same choice of $N$ as for polynomial certificates, with a harmless
change in constants if maximum degree is used. For the upper bound,
the polynomial certificates already constructed have the rational
representation $P=V$, $Q=1$.
\end{proof}

\section{Conclusion}
\label{sec:discussion}
The global and regional results describe different obstructions. Globally, even the least possible nonlinear dimension and degree admit exponentially stable fields with no polynomial Lyapunov function. The exact parameter calculation in Theorem~\ref{thm:global} shows that this failure occurs for every $K>1$, whereas $K=1$ guarantees the quadratic norm. On bounded regions, SOS Lyapunov functions do exist, and they can be globally positive definite and coercive. Their required degree nevertheless has intrinsic exponential growth in $L/\lambda$ in the stated fixed classes.

The lower bound is a limitation on the certificate representation. It applies to every strict polynomial Lyapunov function and to rational functions regular on the punctured verification ball, without a coefficient bound, a numerical conditioning requirement, or a prescribed decrease margin. It does not by itself give a running-time lower bound for every stability-analysis algorithm. The upper bound likewise controls the degree of $V$, not coefficient bit complexity or the degree of a complete Positivstellensatz certificate for $-\Lie V$ on the ball.

The construction establishes finite-itinerary branching with exact return comparisons; a hyperbolic horseshoe or a conjugacy to an infinite shift is not needed. The equal-radius step is essential, because a general strict Lyapunov function need not be radially monotone.

\appendix
\section{An explicit smooth-extension bound}
\label{app:extension}
This appendix supplies an explicit choice for the constant $M$ in Section~\ref{sec:upper}. Work after normalization $R=L=1$. Since $f(0)=0$, $\norm{f(x)}\le\norm{x}$ on $B_1$. Set $B_0=2(K+1)$. Expand each component of $f(y/\sqrt n)$ in the tensor Chebyshev basis on $[-1,1]^n$. The coefficients have magnitude at most $2^n$ by the cosine integral formula. There are at most $(d+1)^n$ terms, and the sum of absolute monomial coefficients of $T_j$ is at most $3^j$ by its recurrence. Substituting $y=\sqrt n x$ bounds the sum of absolute monomial coefficients of each component of $f$ by
\[
 P=2^n(d+1)^n(3\sqrt n)^{nd}.
\]
Differentiating monomials bounds the value and multilinear derivative norms through order two on $B_{B_0}$ by $n^2(1+d)^3P(1+B_0)^d$.

Let $\zeta(v)=1$ for $v\le0$, $\zeta(v)=0$ for $v\ge1$, and
\[
 \zeta(v)=1-140\int_0^v u^3(1-u)^3\,du\qquad(0\le v\le1).
\]
The cutoff is $C^3$ and its derivatives through order three are bounded by $10^5$. Define
\[
 F(x)=f(x)\zeta(\norm{x}^2-(K+1)^2).
\]
It agrees with $f$ on $B_{K+1}$ and is supported in $B_{B_0}$. Product and chain rules give
\begin{equation}
 \max\{\norm{F}_\infty,\norm{DF}_\infty,\norm{D^2F}_\infty\}
 \le M:=10^9 n^2(1+d)^3P(1+B_0)^{d+3}.
\label{eq:explicit-extension}
\end{equation}
For example, the cutoff and its derivatives after composition with $\norm{x}^2-(K+1)^2$ are bounded by $10^6(1+B_0)^3$ through order three; the product rule has at most eight terms. The displayed constant is conservative. Only its dependence on the fixed parameters $n,d,K$ enters the exponential degree order.

\section*{Acknowledgments}
The authors would like to thank Zixin Liu (Guotai Junan Risk Management Co., Ltd.) for helpful discussions and constructive feedback during the development of this work.


\begin{thebibliography}{99}
\bibitem{Peet2009}
M.~M.~Peet.
Exponentially stable nonlinear systems have polynomial Lyapunov functions on bounded regions.
\emph{IEEE Transactions on Automatic Control}, 54(5):979--987, 2009.
doi:\href{https://doi.org/10.1109/TAC.2009.2017116}{10.1109/TAC.2009.2017116}.

\bibitem{PeetPap2012}
M.~M.~Peet and A.~Papachristodoulou.
A converse sum of squares Lyapunov result with a degree bound.
\emph{IEEE Transactions on Automatic Control}, 57(9):2281--2293, 2012.
doi:\href{https://doi.org/10.1109/TAC.2012.2190163}{10.1109/TAC.2012.2190163}.

\bibitem{AP2013}
A.~A.~Ahmadi and P.~A.~Parrilo.
Stability of polynomial differential equations: Complexity and converse Lyapunov questions.
\emph{arXiv:1308.6833}, 2013.
\url{https://arxiv.org/abs/1308.6833}.

\bibitem{AKP2011}
A.~A.~Ahmadi, M.~Krsti\'c, and P.~A.~Parrilo.
A globally asymptotically stable polynomial vector field with no polynomial Lyapunov function.
In \emph{50th IEEE Conference on Decision and Control and European Control Conference}, pages 7579--7580, 2011.

\bibitem{BR2005}
A.~Bacciotti and L.~Rosier.
\emph{Liapunov Functions and Stability in Control Theory}.
Communications and Control Engineering, Springer, second edition, 2005.
doi:\href{https://doi.org/10.1007/b139028}{10.1007/b139028}.

\bibitem{PeetDerivatives2009}
M.~M.~Peet.
A generalized chain rule and a bound on the continuity of solutions and converse Lyapunov functions.
In \emph{48th IEEE Conference on Decision and Control}, pages 3155--3161, 2009.

\bibitem{LF2026}
J.~Liu and M.~Fitzsimmons.
A globally asymptotically stable planar homogeneous polynomial vector field with no polynomial Lyapunov function.
\emph{arXiv:2607.16171v1}, 2026.
\url{https://arxiv.org/abs/2607.16171}.

\bibitem{Korda2026}
M.~Korda.
Lyapunov stability of polynomial vector fields is undecidable.
\emph{arXiv:2609.22058v2}, 2026.
\url{https://arxiv.org/abs/2609.22058}.

\bibitem{DN1979}
R.~Devaney and Z.~Nitecki.
Shift automorphisms in the H\'enon mapping.
\emph{Communications in Mathematical Physics}, 67:137--146, 1979.

\bibitem{Massera1956}
J.~L.~Massera.
Contributions to stability theory.
\emph{Annals of Mathematics}, 64(1):182--206, 1956.

\bibitem{Kurzweil1956}
J.~Kurzweil.
On the inversion of Ljapunov's second theorem on stability of motion.
\emph{American Mathematical Society Translations, Series 2}, 24:19--77, 1963 (Russian original, 1956).

\bibitem{Rosier1992}
L.~Rosier.
Homogeneous Lyapunov function for homogeneous continuous vector field.
\emph{Systems \& Control Letters}, 19(6):467--473, 1992.

\bibitem{TeelPraly2000}
A.~R.~Teel and L.~Praly.
A smooth Lyapunov function from a class-$\mathcal{KL}$ estimate involving two positive semidefinite functions.
\emph{ESAIM: Control, Optimisation and Calculus of Variations}, 5:313--367, 2000.

\bibitem{GieslHafstein2015Survey}
P.~Giesl and S.~Hafstein.
Review on computational methods for Lyapunov functions.
\emph{Discrete and Continuous Dynamical Systems -- Series B}, 20(8):2291--2331, 2015.

\bibitem{GieslHafstein2015CPA}
P.~Giesl and S.~Hafstein.
Computation and verification of Lyapunov functions.
\emph{SIAM Journal on Applied Dynamical Systems}, 14(4):1663--1698, 2015.

\bibitem{Parrilo2000}
P.~A.~Parrilo.
\emph{Structured Semidefinite Programs and Semialgebraic Geometry Methods in Robustness and Optimization}.
PhD thesis, California Institute of Technology, 2000.

\bibitem{PapachristodoulouPrajna2002}
A.~Papachristodoulou and S.~Prajna.
On the construction of Lyapunov functions using the sum of squares decomposition.
In \emph{Proceedings of the 41st IEEE Conference on Decision and Control}, pages 3482--3487, 2002.

\bibitem{TanPackard2008}
W.~Tan and A.~Packard.
Stability region analysis using polynomial and composite polynomial Lyapunov functions and sum-of-squares programming.
\emph{IEEE Transactions on Automatic Control}, 53(2):565--571, 2008.

\bibitem{Chesi2011}
G.~Chesi.
\emph{Domain of Attraction: Analysis and Control via SOS Programming}, volume 415 of \emph{Lecture Notes in Control and Information Sciences}.
Springer, 2011.

\bibitem{HenrionKorda2014}
D.~Henrion and M.~Korda.
Convex computation of the region of attraction of polynomial control systems.
\emph{IEEE Transactions on Automatic Control}, 59(2):297--312, 2014.

\bibitem{AhmadiElKhadir2018}
A.~A.~Ahmadi and B.~El~Khadir.
A globally asymptotically stable polynomial vector field with rational coefficients and no local polynomial Lyapunov function.
\emph{Systems \& Control Letters}, 121:50--53, 2018.
doi:\href{https://doi.org/10.1016/j.sysconle.2018.07.013}{10.1016/j.sysconle.2018.07.013}.

\bibitem{AhmadiElKhadir2020}
A.~A.~Ahmadi and B.~El~Khadir.
On algebraic proofs of stability for homogeneous vector fields.
\emph{IEEE Transactions on Automatic Control}, 65(1):325--332, 2020.

\bibitem{AhmadiJungers2016}
A.~A.~Ahmadi and R.~M.~Jungers.
Lower bounds on complexity of Lyapunov functions for switched linear systems.
\emph{Nonlinear Analysis: Hybrid Systems}, 21:118--129, 2016.

\bibitem{AhmadiJungersParriloRoozbehani2014}
A.~A.~Ahmadi, R.~M.~Jungers, P.~A.~Parrilo, and M.~Roozbehani.
Joint spectral radius and path-complete graph Lyapunov functions.
\emph{SIAM Journal on Control and Optimization}, 52(1):687--717, 2014.

\bibitem{Putinar1993}
M.~Putinar.
Positive polynomials on compact semi-algebraic sets.
\emph{Indiana University Mathematics Journal}, 42(3):969--984, 1993.

\bibitem{NieSchweighofer2007}
J.~Nie and M.~Schweighofer.
On the complexity of Putinar's Positivstellensatz.
\emph{Journal of Complexity}, 23(1):135--150, 2007.

\bibitem{BaldiMourrain2023}
L.~Baldi and B.~Mourrain.
On the effective Putinar's Positivstellensatz and moment approximation.
\emph{Mathematical Programming}, 200(1):71--103, 2023.

\bibitem{BaldiSlot2024}
L.~Baldi and L.~Slot.
Degree bounds for Putinar's Positivstellensatz on the hypercube.
\emph{SIAM Journal on Applied Algebra and Geometry}, 8(1):1--25, 2024.
doi:\href{https://doi.org/10.1137/23M1555430}{10.1137/23M1555430}.

\bibitem{ZhaoGan2026Putinar}
Y.~Zhao and T.~Gan.
Sharp degree bounds for Putinar certificates in terms of the positivity margin via analytic sums of squares.
\emph{arXiv:2610.26976v2}, 2026.
\url{https://arxiv.org/abs/2610.26976v2}.

\bibitem{Ahmadi2012}
A.~A.~Ahmadi.
On the difficulty of deciding asymptotic stability of cubic homogeneous vector fields.
In \emph{American Control Conference (ACC)}, pages 3334--3339, 2012.

\bibitem{ShevchenkoLiuLiu2026}
I.~Shevchenko, J.~Liu, and X.~Liu.
Global asymptotic stability of homogeneous polynomial vector fields is undecidable.
\emph{arXiv:2610.12434}, 2026.
\url{https://arxiv.org/abs/2610.12434}.
\end{thebibliography}
\end{document}